\documentclass[]{raa_twocolumn}
\usepackage{lineno}
\usepackage{orcidlink}
\usepackage{graphicx,times}
\usepackage{natbib}
\usepackage{amssymb,amsmath}
\usepackage{caption}
\usepackage{multirow}
\bibpunct{(}{)}{;}{a}{}{,}
\def\gtorder{\mathrel{\raise.3ex\hbox{$>$}\mkern-14mu
             \lower0.6ex\hbox{$\sim$}}}
\def\ltorder{\mathrel{\raise.3ex\hbox{$<$}\mkern-14mu
             \lower0.6ex\hbox{$\sim$}}}

\begin{document}

   \title{Characterizing the \textit{Gaia} DR4 Parallax Zero Point with Standard Candles}

 \volnopage{ {\bf 20XX} Vol.\ {\bf X} No. {\bf XX}, 000--000}
   \setcounter{page}{1}

   \author{Shunhong Deng\inst{1}\,\orcidlink{0009-0008-5286-1060}, Yang Huang\inst{1,2,7}\,\orcidlink{0000-0003-3250-2876}, Shunxuan He\inst{3,4}\,\orcidlink{0009-0007-4233-5334}, Qikang Feng\inst{5,6}, Haozhu Fu\inst{5,6}\,\orcidlink{0009-0002-4542-8046}, Chuanjie Zheng\inst{1}\,\orcidlink{0009-0006-7556-8401}
   }

   \institute{School of Astronomy and Space Science, University of Chinese Academy of Sciences, Beijing 100049, China\\
        \and
        National Astronomical Observatories, Chinese Academy of Sciences, 20A Datun Road, Chaoyang District, Beijing 100101, China\\
        \and
        School of Physics and Astronomy, Beijing Normal University, Beijing 100875, People’s Republic of China
        \and
        Institute for Frontiers in Astronomy and Astrophysics, Beijing Normal University, Beijing 102206, China 
        \and
        Kavli Institute of Astronomy and Astrophysics, Peking University, 5 Yiheyuan Road, Haidian District, Beijing 100871, China \\
        \and
        Department of Astronomy, Peking University, 5 Yiheyuan Road, Haidian District, Beijing 100871, China
        \and
        Corresponding Author: huangyang@ucas.ac.cn\\
\vs \no
   {\small Received 20XX Month Day; accepted 20XX Month Day}
}
\abstract{
\textit{Gaia} Data Release 4 (DR4) delivers astrometric measurements with substantially improved precision over previous releases. Accurate stellar distance estimates, however, require careful characterization and correction of systematic parallax biases. In this work, we evaluate the tentative parallax zero-point correction for \textit{Gaia} DR4 using three types of standard candles: 72,007 primary red clump stars (PRCs), 54,441 RR Lyrae stars (RRLs), and 2,921 classical Cepheids (DCEPs). Based on common sources between DR3 and DR4, the formal parallax uncertainties are reduced by 43.4\%, 31.0\%, and 38.9\% for PRCs, RRLs, and DCEPs, respectively. Applying the tentative zero-point correction reduces the global parallax offsets from approximately $-55\,\mu$as to $+3.90$, $+1.79$, and $+2.15\,\mu$as for the three populations, respectively. The residual parallax offsets show little dependence on apparent magnitude but exhibit a systematic colour dependence, with median residuals at the red end approximately $13$--$14\,\mu$as lower than those at intermediate colours, although this trend may be partly affected by extinction-related uncertainties in the photometric distances of the standard candles. An independent test using 210,447 member stars of 3,905 open clusters confirms the presence of systematic negative parallax residuals at the red end. Our results demonstrate that the tentative zero-point correction effectively removes the bulk of the systematic parallax bias in \textit{Gaia} DR4, while highlighting the need for further refinement of the correction at red colours.
\keywords{Standard candles (1563) --- Space astrometry (1541) --- Stellar parallax (1618)}
}
\authorrunning{Deng et al.}
\titlerunning{\textit{Gaia} DR4 Parallax Zero Point with Standard Candles}
\maketitle

\section{Introduction}
\label{sec:intro}

\par Accurate stellar distances are fundamental to studies of the structure and evolution of the Milky Way. Based on the first 66 months of observations, \textit{Gaia} Data Release 4 (DR4) provides high-confidence full astrometry for about 1.835 billion sources \citep{Hernandez2026}. The astrometric precision has improved considerably compared to \textit{Gaia} Early Data Release 3 (EDR3) \citep{Lindegren2021a}. However, \textit{Gaia} parallaxes suffer from systematic biases that depend on the magnitude, colour and position of the sources.

\begin{figure*}[!t]
\centering
\includegraphics[width=\textwidth]{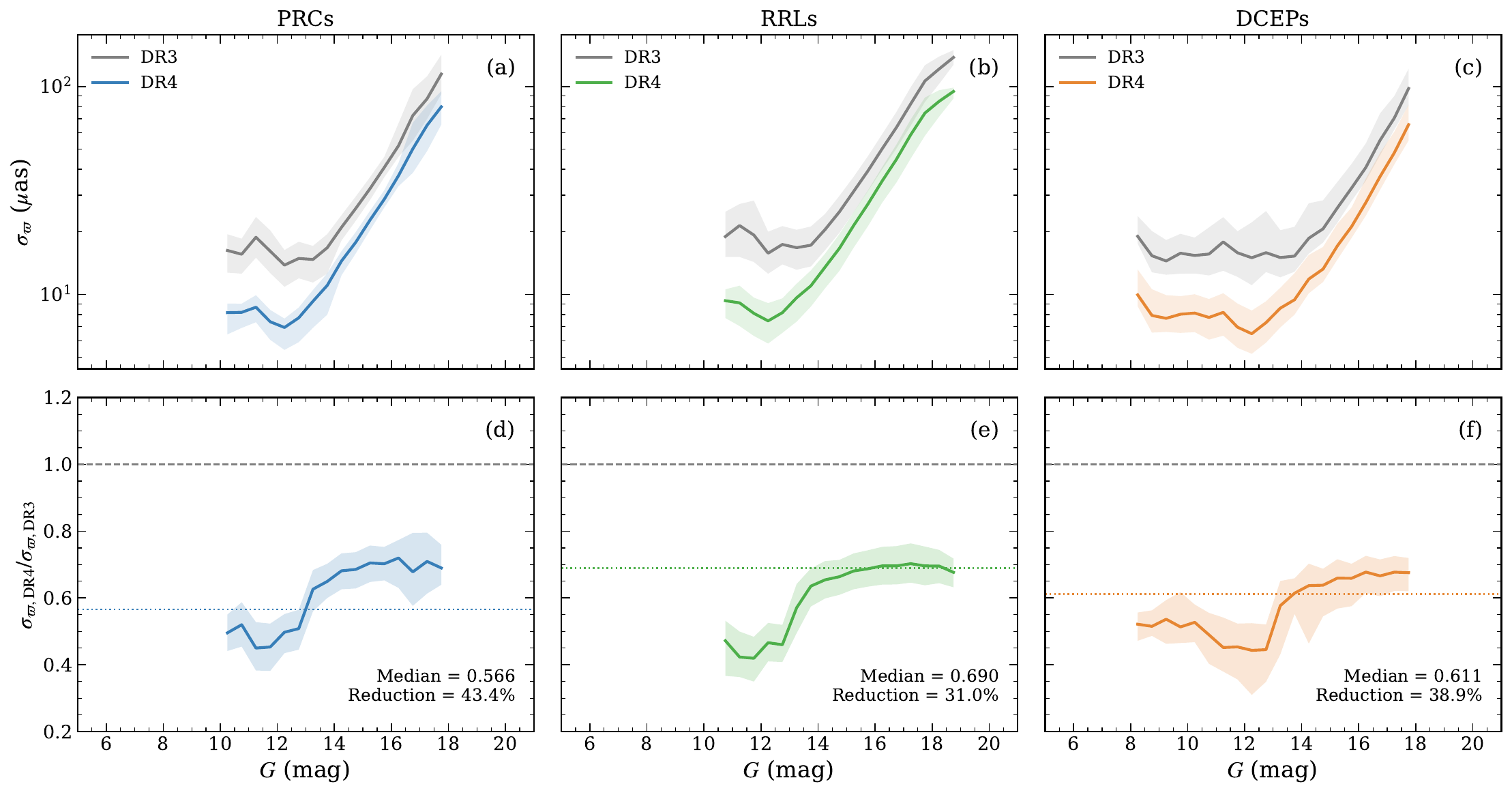}
\caption{Comparison of the formal parallax uncertainties between \textit{Gaia} DR3 and DR4 for the common PRCs (left), RRLs (middle) and DCEPs (right). The upper panels show the parallax uncertainties as a function of $G$ magnitude, and the lower panels show the corresponding ratios ($\sigma_{\varpi,{\rm DR4}}/\sigma_{\varpi,{\rm DR3}}$). The shaded regions indicate the 16th to 84th percentile ranges. Each bin contains at least 100 stars for PRCs and RRLs, and 20 stars for DCEPs. The solid lines represent the median values in individual magnitude bins. The horizontal dotted lines indicate the median ratios of the individual samples, while the dashed lines indicate a ratio of unity.}
\label{fig:precision}
\end{figure*}

\par \citet[][hereafter L21]{Lindegren2021b} derived recipes for the parallax bias of Gaia EDR3 sources with five- and six-parameter astrometric solutions. These recipes have been examined using various stellar samples \citep[e.g.,][]{Huang2021,Groenewegen2021,Maiz Apellaniz2022}. Although the L21 correction removes the bulk of the parallax bias, residual systematics persist, particularly in the form of spatial variations across the sky \citep{Huang2021}. 
\par For \textit{Gaia} DR4, \citet[][hereafter L26]{Lindegren2026} have developed a tentative parallax zero-point correction using quasars, physical stellar pairs, and members of globular and open clusters (OCs), with additional validation using stars in the Magellanic Clouds. At intermediate colours, the sky-averaged parallax bias varies with apparent magnitude, ranging from approximately $-62$ to $-40\,\mu$as.
For quasars, applying the correction shifts the mean parallax in the spatially smoothed sky maps from $-46$ to $-0.3\,\mu$as, while reducing the spatial dispersion from $7.7$ to $3.5\,\mu$as.

\par Given the tentative nature of the L26 correction, independent tests using different stellar populations are valuable for assessing its performance and
characterizing any residual systematics. In this work, we assess the \textit{Gaia} DR4 parallax zero-point correction using three types of standard candles:
primary red clump stars (PRCs), RR Lyrae stars (RRLs), and classical Cepheids (DCEPs). These populations provide independent photometric distance estimates
and span complementary ranges of apparent magnitude, colour, and sky position, enabling complementary tests of the parallax zero-point correction. We further use
OC members to investigate the residual colour dependence. Our analysis serves as an independent assessment of the L26 correction and provides observational guidance for its future refinement.

\par This paper is organized as follows. Section~\ref{sec:data} describes the data and sample selection. Section~\ref{sec:results} presents our assessment of the L26 correction. Finally, we summarize our results in Section~\ref{sec:summary}.

\section{Data and Sample Selection}
\label{sec:data}
\begin{figure*}[!t]
\centering
\includegraphics[width=\textwidth]{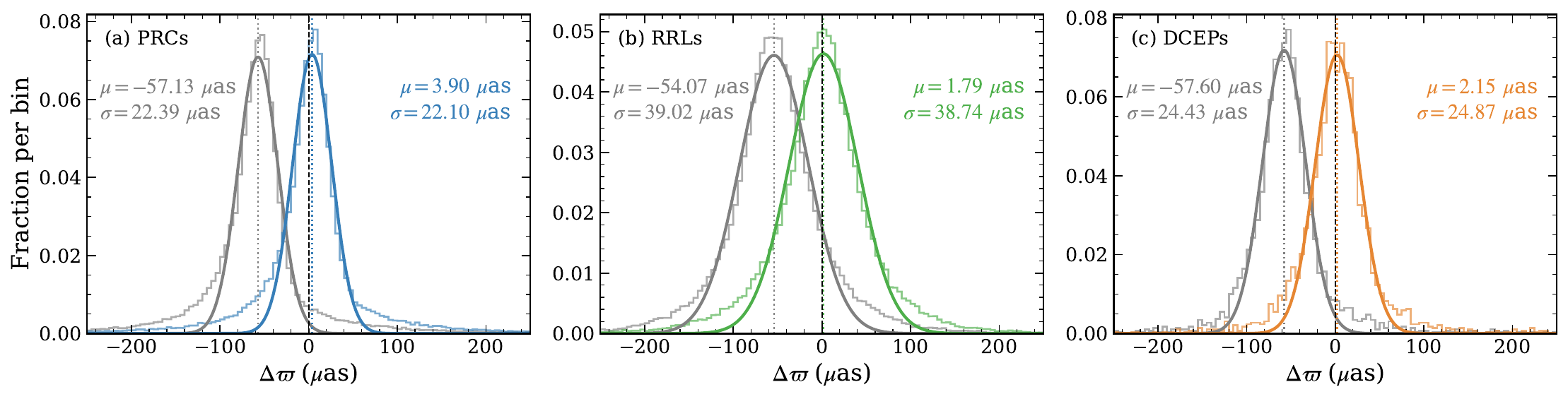}
\caption{Distributions of parallax residuals in \textit{Gaia} DR4 for PRCs (left), RRLs (middle), and DCEPs (right). The grey and coloured histograms show the distributions before and after applying the L26 correction, respectively.
The solid curves represent Gaussian fits to the corresponding distributions, with the fitted means ($\mu$) and standard deviations ($\sigma$) indicated in each panel in units of $\mu$as. The vertical dotted lines mark the fitted means, while the vertical black dashed lines indicate zero parallax residual.}
\label{fig:global}
\end{figure*}

\par We adopt three samples of standard candles with photometric distance estimates to assess the parallax bias, and a sample of OC members to further investigate its colour dependence.

\par \citet{Huang2020} identified about 140,000 PRCs from LAMOST spectra with signal-to-noise ratios (S/N) greater than 20. Their distances are derived from $K_s$-band absolute magnitudes, accounting for the dependence on stellar age and metallicity, with typical uncertainties of 5--10\%. Following \citet{Huang2021}, we select stars with S/N $>50$, distances larger than 0.85\,kpc, ages between 2 and 14\,Gyr, and $K_s$-band photometric uncertainties smaller than 0.03\,mag, yielding a sample of 81,826 PRCs.

\par The RRL sample is taken from the catalogue of \citet{Li2023}, which provides photometric metallicities and distances for 135,873 RRLs, including fundamental-mode (RRab) and first-overtone (RRc) pulsators. The distances are derived from $G$-band absolute magnitude--metallicity relations and near-infrared period--luminosity--metallicity relations, with typical uncertainties of 9.91\% and 9.77\% for RRab and RRc stars, respectively. We retain stars with relative photometric distance uncertainties smaller than 10\% and consistent pulsation types in \citet{Li2023} and \textit{Gaia} DR4 \citep{Clementini2026}. A total of 73,720 RRLs satisfy these criteria.

\par We adopt the catalogue of 3,424 Galactic DCEPs from \citet{Skowron2025}. The distances are derived from mid-infrared period--luminosity relations, with extinction corrections based on a three-dimensional dust map, and have an average relative uncertainty of about 6\%. Similar to RRLs, we retain stars with relative photometric distance uncertainties smaller than 10\%. After this cut, 3,417 DCEPs remain.

\par We cross-match the three samples with \textit{Gaia} DR4 \citep{Creevey2026} and apply the following astrometric quality cuts:
\begin{enumerate}
    \renewcommand{\labelenumi}{(\arabic{enumi})}
    \item Renormalized unit weight error (RUWE) $<1.4$: to select sources with a good fit of the single-star astrometric model to the observations;
    \item \texttt{unreliable\_astrometry} = \texttt{False}: to exclude sources flagged as having unreliable astrometry;
    \item \texttt{astrometric\_params} = 95: to select sources with six-parameter astrometric solutions;
    \item $\sigma_{\varpi}<0.1$\,mas: to exclude sources with large formal parallax uncertainties.
\end{enumerate}
Our final samples consist of 72,007 PRCs, 54,441 RRLs and 2,921 DCEPs, respectively.

\par To quantify the improvement in parallax precision from DR3 to DR4, we cross-match the three standard-candle samples with \textit{Gaia} DR3. Figure~\ref{fig:precision} compares the formal parallax uncertainties for sources common to both releases as a function of $G$ magnitude. Based on
the median uncertainty ratios ($\sigma_{\varpi,{\rm DR4}}/\sigma_{\varpi,{\rm DR3}}$), the formal parallax uncertainties in DR4 are reduced by 43.4\%, 31.0\%, and 38.9\% for PRCs, RRLs, and DCEPs, respectively. The improvement is particularly pronounced for bright sources with $G\lesssim13$\,mag.

\par For a complementary test, we adopt the \textit{Gaia} DR3-based OC catalogue of \citet{Hunt2024}, which provides membership probabilities, distances ($d_{\rm cl}$), characteristic radii ($R_{50}$) and visual extinctions ($A_V$). After cross-matching with \textit{Gaia} DR4, we retain members with probabilities $P\geq0.9$ and available parallaxes, tentative parallax bias and $G$, $G_{\rm BP}$ and $G_{\rm RP}$ photometry. We require at least 20 retained members per cluster and impose $R_{50}/d_{\rm cl}^{2}\leq5\times10^{-6}\, \mathrm{pc}^{-1}$ to minimize the effect of intrinsic cluster depth on our parallax zero-point analysis.
Assuming a characteristic line-of-sight depth comparable to $R_{50}$, this criterion limits the corresponding intrinsic parallax variation to approximately $5\,\mu$as (see also \citealt{Gaia2017_OC}). The final sample contains 210,447 members in 3,905 clusters.


\section{Assessment of \textit{Gaia} DR4 Parallaxes}
\label{sec:results}

\subsection{Parallax zero-point}
\par We compare the \textit{Gaia} DR4 parallaxes ($\varpi$) with the photometric parallaxes ($\varpi_{\rm phot}=1/d_{\rm phot}$, in mas for distances in kpc). The parallax residuals before and after correction are defined as
\begin{equation}
\Delta\varpi=\varpi-\varpi_{\rm phot},
\end{equation}
and
\begin{equation}
\Delta\varpi^{\rm corr}= \varpi^{\rm corr} - \varpi_{\rm phot} =(\varpi-Z)-\varpi_{\rm phot}, 
\end{equation}
where $Z$ is the tentative parallax bias given by L26, available in the \textit{Gaia} archive\footnote{\url{https://gea.esac.esa.int/archive/}} as \texttt{tentative\_parallax\_bias}.

\par Figure~\ref{fig:global} shows the distributions of the parallax residuals before and after correction. The centres ($\mu$) and widths ($\sigma$) of Gaussian fits to the residual distributions are listed in Table~\ref{tab:offsets}. Before correction, the parallaxes of all three samples show offsets of about $-55\,\mu$as. The L26 correction reduces the offsets to $+3.90$, $+1.79$ and $+2.15\,\mu$as for PRCs, RRLs and DCEPs, respectively. The small offsets found for all three samples suggest that the L26 correction accounts for most of the global parallax bias. The widths of the distributions remain nearly unchanged, as they reflect the uncertainties in both the \textit{Gaia} parallaxes and the photometric distances.

\begin{table}[!t]
\centering
\caption{Centres ($\mu$) and widths ($\sigma$) of Gaussian fits to the \textit{Gaia} DR4 parallax residual distributions before and after the L26 correction, in units of $\mu$as.}
\label{tab:offsets}
\setlength{\tabcolsep}{8pt}
\renewcommand{\arraystretch}{1.3}
\begin{tabular}{crrrr}\hline\hline
\multirow{2}{*}{Sample}&\multicolumn{2}{c}{Raw}&\multicolumn{2}{c}{Corrected}\\
\cline{2-3}\cline{4-5}
&$\mu$&$\sigma$&$\mu$&$\sigma$\\\hline
PRCs  &$-57.13$&22.39&3.90&22.10\\
RRLs  &$-54.07$&39.02&1.79&38.74\\
DCEPs &$-57.60$&24.43&2.15&24.87\\\hline
\end{tabular}
\end{table}
\begin{figure*}[htbp]
\centering
\includegraphics[width=\textwidth]{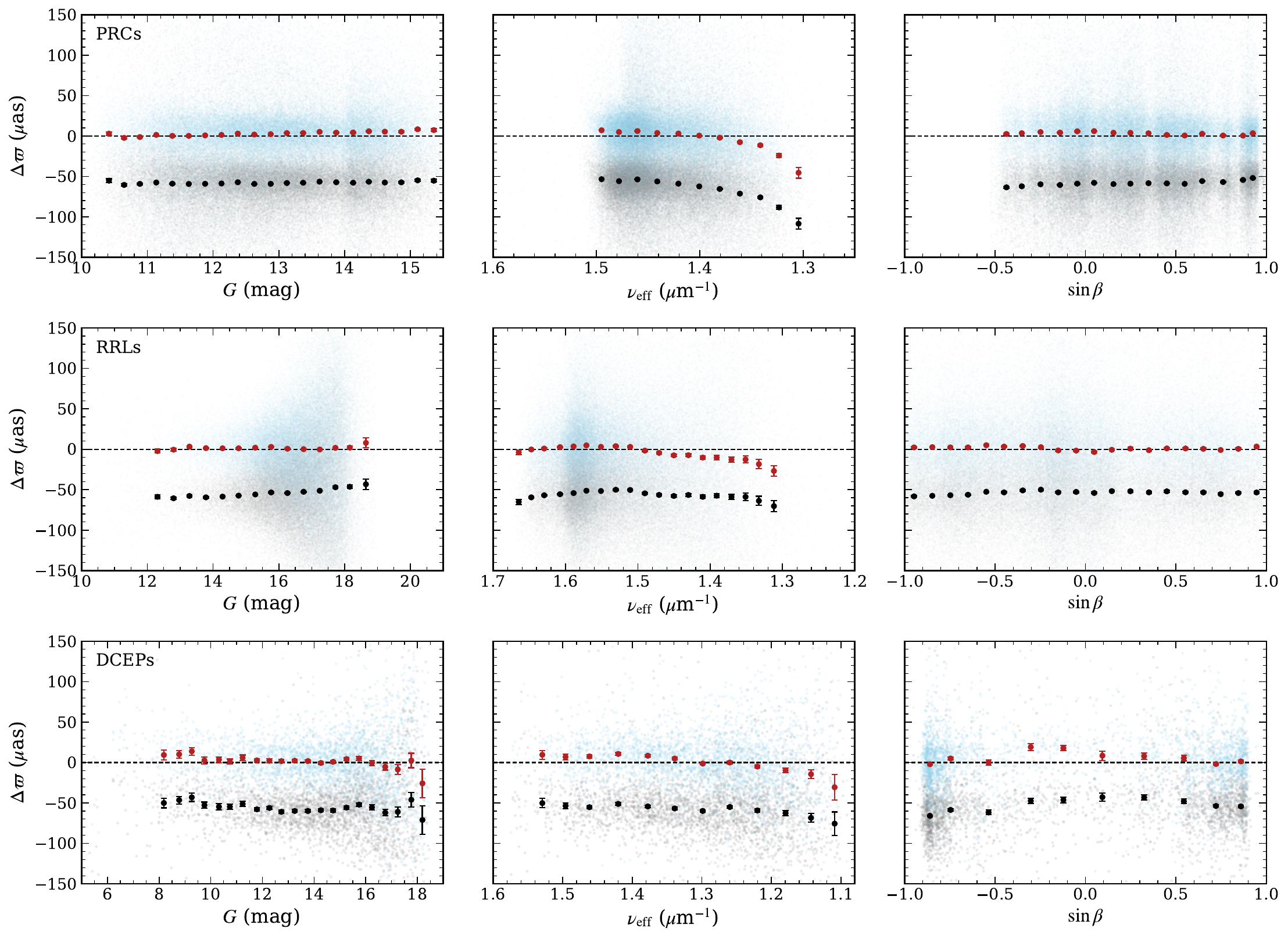}
\caption{\textit{Gaia} DR4 parallax residuals as a function of $G$ magnitude (left), effective wavenumber $\nu_{\rm eff}$ (middle) and the sine of ecliptic latitude $\sin\beta$ (right) for PRCs, RRLs and DCEPs (from top to bottom). The grey and light blue dots represent individual stars before and after the L26 correction, respectively. The black and red symbols represent the median residuals in individual bins before ($\Delta\varpi$) and after ($\Delta\varpi^{\rm corr}$) correction, respectively, with error bars indicating the estimated uncertainties of the medians. The horizontal dashed lines mark zero residual. Each bin contains at least 100 stars for PRCs and RRLs, and 20 stars for DCEPs.}
\label{fig:trends}
\end{figure*}
\begin{figure*}[htbp]
\centering
\includegraphics[width=\textwidth]{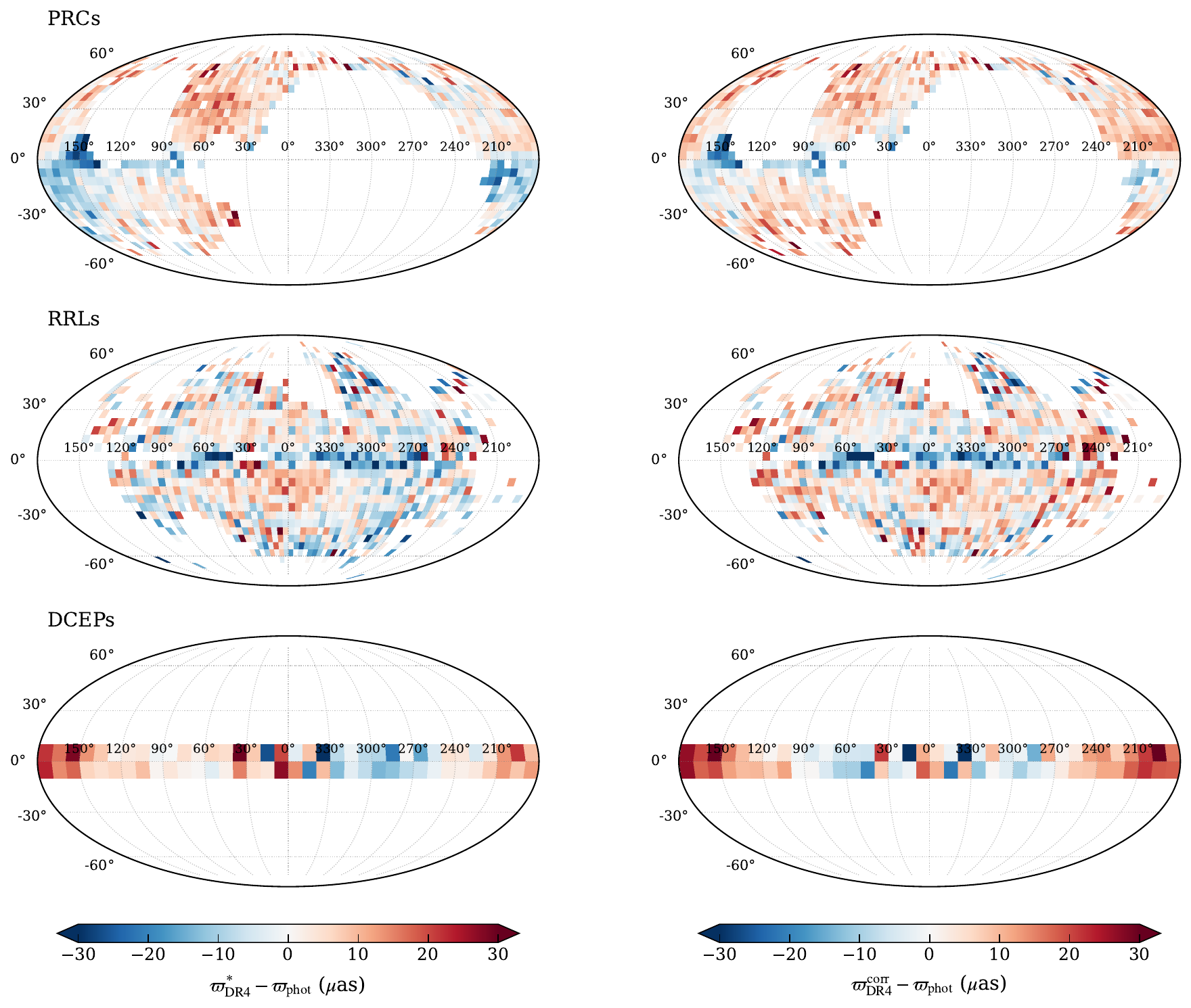}
\caption{Spatial distributions of the \textit{Gaia} DR4 parallax residuals in Galactic coordinates for PRCs, RRLs and DCEPs (from top to bottom). The left panels show the residuals after removal of the magnitude dependence, while the right panels show those after applying the L26 correction. Each pixel represents the median parallax residual of stars within that pixel. Each pixel spans $5^\circ\times5^\circ$ for PRCs and RRLs and $10^\circ\times10^\circ$ for DCEPs in Galactic longitude and latitude. Each pixel contains at least 10 stars for PRCs and RRLs and 5 stars for DCEPs. Pixels with insufficient numbers of stars are left blank. All panels share the same colour scale.}
\label{fig:sky}
\end{figure*}

\subsection{Dependence on magnitude, colour and position}

\par Following \citet{Huang2021}, we examine the dependence of the parallax residuals on $G$ magnitude, effective wavenumber ($\nu_{\rm eff}$) and the sine of ecliptic latitude ($\sin\beta$), as shown in Figure~\ref{fig:trends}. For all three samples, the residuals after the L26 correction are generally close to zero over most of the magnitude ranges. However, negative residuals are found towards the red end, reaching about $-45$ and $-25\,\mu$as for PRCs and RRLs, respectively. A similar trend is seen for DCEPs, though with larger uncertainties. No strong dependence on ecliptic latitude is found for PRCs and RRLs, while some variations remain for DCEPs.

\par In contrast to L21, which describes the position dependence of the parallax bias in terms of ecliptic latitude, L26 adopts spherical harmonics to account for variations over the sky. We therefore further examine the spatial distributions of the parallax residuals. As in \citet{Huang2021}, we first remove the magnitude dependence of the uncorrected parallax residuals,
\begin{equation}
\varpi^*=\varpi-f(G),
\end{equation}
where $f(G)$ is the median uncorrected parallax residual in bins of 0.5\,mag for each sample.

\par Figure~\ref{fig:sky} shows the spatial distributions of $\varpi^*_{\rm DR4}-\varpi_{\rm phot}$ and $\varpi^{\rm corr}_{\rm DR4}-\varpi_{\rm phot}$ in Galactic coordinates, with 700, 995 and 72 valid spatial bins for PRCs, RRLs and DCEPs, respectively. Compared to the magnitude-detrended residuals, the scaled median absolute deviations (MADs, with a scaling factor of 1.4826) of the spatially binned residuals after the L26 correction decrease from 7.89 to 6.53\,$\mu$as for PRCs and from 9.40 to 8.99\,$\mu$as for RRLs, but increase from 8.36 to 11.97\,$\mu$as for DCEPs. Despite the small global offsets, spatial variations of several to tens of $\mu$as remain in all three samples. The relatively small sample of DCEPs limits our assessment of their spatial variations. Moreover, most DCEPs are located in the Galactic disc, where extinction remains non-negligible even at mid-infrared wavelengths \citep{Skowron2025}. Uncertainties in extinction corrections may therefore contribute to the spatial residuals through their effects on the photometric distances.

\begin{figure*}[htbp]
\centering
\includegraphics[width=\textwidth]{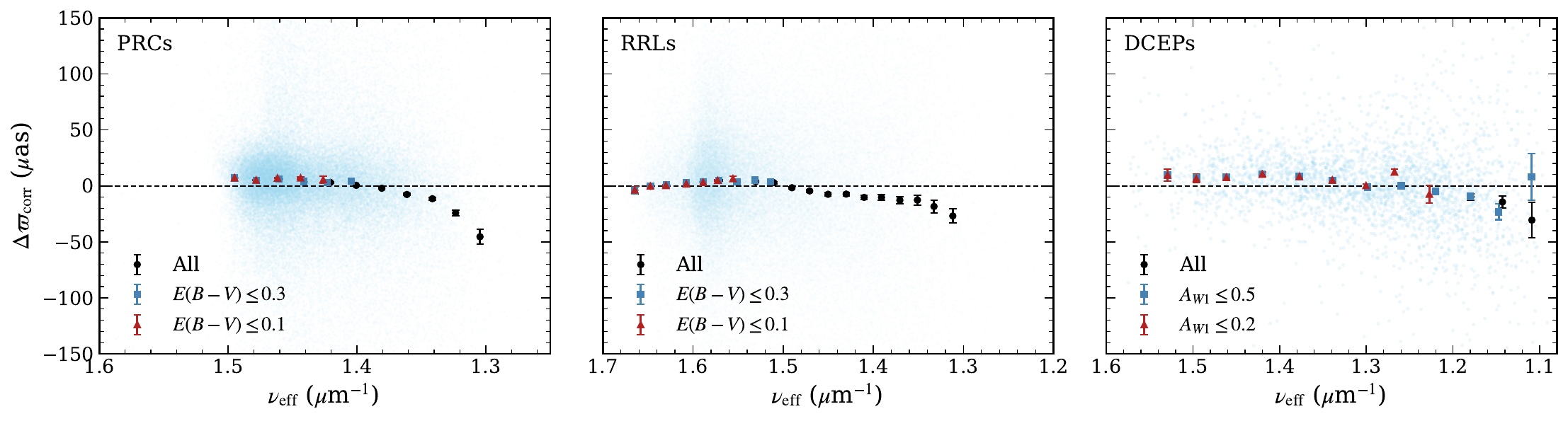}
\caption{Corrected parallax residuals as a function of effective wavenumber ($\nu_{\rm eff}$) under different extinction cuts for PRCs (left), RRLs (middle) and DCEPs (right). The light blue dots represent individual stars. The black circles, blue squares and red triangles with error bars represent the median residuals in individual colour bins for the full samples and the two extinction-limited subsamples, respectively, as indicated in each panel. Each bin contains at least 100 stars for PRCs and RRLs, and 20 stars for DCEPs. The horizontal dashed lines mark zero residual.}
\label{fig:extinction}
\end{figure*}

\begin{figure*}[htbp]
\centering
\includegraphics[width=\textwidth]{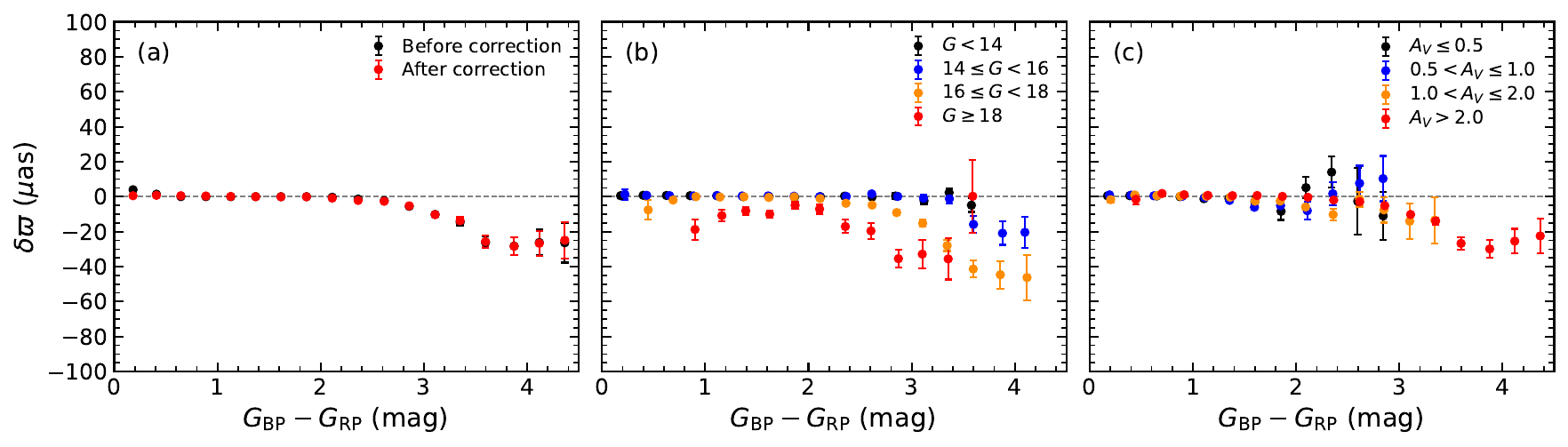}
\caption{Internal parallax residuals as a function of $G_{\rm BP}-G_{\rm RP}$ for 210,447 member stars in 3,905 OCs. Panel (a) shows the results before and after applying the L26 correction, while panels (b) and (c) show the corrected residuals in different $G$ magnitude and $A_V$ ranges, respectively. The symbols and error bars represent the median residuals and their estimated uncertainties in colour bins of 0.25\,mag. Each bin contains at least 20 stars from at least five OCs. The horizontal dashed lines indicate zero residual.}
\label{fig:oc_colour}
\end{figure*}

\subsection{Colour dependence and the effect of extinction}
\label{sec:colour}

\par As shown in Figure~\ref{fig:trends}, negative parallax residuals remain towards the red end for all three tracers after the L26 correction, reaching approximately $-25$ to $-50\,\mu$as in the reddest colour bins. These residuals may arise from colour-dependent systematics in the \textit{Gaia} parallaxes or systematic uncertainties in the extinction corrections adopted in the photometric distance estimates.

\par To quantify the colour dependence, we define red-end samples with $\nu_{\rm eff}$ in the ranges of 1.28--1.38, 1.30--1.45 and 1.10--1.25\,$\mu$m$^{-1}$ for PRCs, RRLs and DCEPs, respectively. Compared to the corresponding reference colour ranges of 1.40--1.50, 1.50--1.65 and 1.30--1.50\,$\mu$m$^{-1}$, the median parallax residuals of the red-end samples are lower by $13.0\pm0.5$, $13.7\pm0.8$ and $13.8\pm1.6\,\mu$as, respectively.

\par Figure~\ref{fig:extinction} shows the colour dependence of the corrected parallax residuals under different extinction cuts. For PRCs and RRLs, a cut of $E(B-V)\leq0.3$\,mag removes nearly all red-end stars, leaving only 11 and 3 stars, respectively. For DCEPs, the residual difference remains at $-13.1\pm1.7\,\mu$as for stars with $A_{W1}\leq0.5$\,mag. A more stringent cut of $A_{W1}\leq0.2$\,mag yields a difference of $-9.1\pm5.0\,\mu$as, although only 59 red-end stars remain.

\par We further compare red-end and reference-colour stars matched in $G$ magnitude (within 0.25\,mag), $\log_{10}d_{\rm phot}$ (within 0.05\,dex) and sky position (within $10^\circ$). The residual differences are $0.3\pm1.0$, $1.9\pm2.9$ and $2.4\pm4.8\,\mu$as for PRCs, RRLs and DCEPs, respectively. However, the matched samples retain only 12--27\% of the original red-end stars and are systematically bluer. Thus, these tests provide limited constraints on the origin of the residuals at the reddest colours.

\par To further investigate the origin of the red-end residuals, we follow \citet{Fabricius2026} and examine the internal parallax differences of OC members, which have nearly the same true parallax. For member $i$ of OC $k$, we define
\begin{equation}
\delta\varpi_{i,k}=\varpi_{i,k}-\mathrm{median}_{j\in k}(\varpi_{j,k}),
\label{eq:oc_raw}
\end{equation}
\begin{equation}
\delta\varpi^{\rm corr}_{i,k}=\varpi^{\rm corr}_{i,k}-\mathrm{median}_{j\in k}(\varpi^{\rm corr}_{j,k}),
\label{eq:oc_corr}
\end{equation}
where $\varpi^{\rm corr}_{i,k}=\varpi_{i,k}-Z_{i,k}$. The median is taken over all retained members of each OC, separately before and after correction. 

\par As shown in Figure~\ref{fig:oc_colour}, negative residuals of about $-30\,\mu$as are found at $G_{\rm BP}-G_{\rm RP}\gtrsim3.5$\,mag, both before and after correction. The trend is more pronounced for faint stars, reaching about $-50\,\mu$as at the reddest colours for $16\leq G<18$\,mag. It is most clearly seen in clusters with $A_V>2$\,mag, while low-extinction clusters have limited red-end coverage. Similar difficulties for red sources were noted by \citet{Fabricius2026} in their wide-binary test. 
Our independent test using OC members confirms the persistence of a systematic parallax offset of $10$--$20\,\mu$as at the red end.

\section{Summary}
\label{sec:summary}

\par In this work, we assess the tentative \textit{Gaia} DR4 parallax zero-point correction of L26 using 72,007 PRCs, 54,441 RRLs and 2,921 DCEPs. Compared to \textit{Gaia} DR3, the formal parallax uncertainties are reduced by 43.4, 31.0 and 38.9\% for the three samples, respectively. The L26 correction reduces the global parallax offsets from about $-55\,\mu$as to $+3.90$, $+1.79$ and $+2.15\,\mu$as, respectively. The corrected residuals exhibit little magnitude dependence over most of the sampled range, although spatial variations persist.

\par For all three tracers, the median parallax residuals at the red end are lower than those at intermediate colours by about $13$--$14\,\mu$as, although this trend may be partly affected by extinction-related uncertainties in the photometric distances of the standard candles. An independent test using OC members confirms the presence of systematic negative parallax residuals at the red end.
Overall, the L26 correction substantially reduces the parallax residuals in \textit{Gaia} DR4, although small systematic residuals persist, particularly at the red end.

\begin{acknowledgements}
\par Y.H. acknowledges the support from the National Science Foundation of China (NSFC grant No. 12422303), the Fundamental Research Funds for the Central Universities (grant Nos. 118900M122, E5EQ3301X2, and E4EQ3301X2), and the National Key R\&D Programme of China (grant No. 2019YFA0405503). 

\par This work has made use of data from the European Space Agency (ESA) mission \textit{Gaia} (\url{https://www.cosmos.esa.int/gaia}), processed by the \textit{Gaia} Data Processing and Analysis Consortium (DPAC; \url{https://www.cosmos.esa.int/web/gaia/dpac/consortium}). Funding for DPAC has been provided by national institutions, in particular those participating in the \textit{Gaia} Multilateral Agreement.

\end{acknowledgements}

\end{document}